\documentclass[11pt,letterpaper]{article}
\usepackage[margin=1.05in]{geometry}
\usepackage{amsmath,amssymb,amsthm,mathptmx}
\usepackage{graphicx,array,booktabs}
\usepackage[super,sort,compress]{cite}
\usepackage[hidelinks]{hyperref}
\newtheorem{proposition}{Proposition}
\newcommand{\keywords}[1]{\par\smallskip\noindent\textit{Keywords}: #1\par}
\date{}
\title{Globally optimal weak measurement and reversal for quantum teleportation under generalized amplitude damping}
\author{Ming-Ming Wang\\[4pt]
\small School of Cybersecurity, Xi'an Polytechnic University\\
\small Xi'an 710048, China\\
\small\href{mailto:bluess1982@126.com}{bluess1982@126.com}}

\begin{document}
\maketitle

\begin{abstract}
Weak measurement and reversal can improve quantum teleportation fidelity at the cost of a reduced probability of successful resource preparation. We investigate this trade-off when one qubit of a Bell pair is transmitted through a generalized amplitude-damping channel. Within a fixed Bell--Pauli teleportation protocol, we jointly optimize the amplitudes of the diagonal premeasurement and reversal filters to maximize the conditional average teleportation fidelity subject to a minimum success probability. By fixing the product of the two filter amplitudes, we reduce the optimization at each fixed product to the endpoints of a feasible interval. We further prove that the global constrained optimum can be obtained by evaluating a finite set of algebraic candidates. For a minimum success probability of 0.5 and channel parameters $\gamma=0.5$ and $h=0.75$, the two-filter protocol achieves a fidelity of 0.838 with a success probability of 0.552, compared with 0.823 and 0.833 for independently optimized premeasurement and reversal alone, respectively. Under strong damping, postselection can yield a product state whose teleportation fidelity reaches the classical threshold of two-thirds. Thus, an improvement over a single-filter protocol does not necessarily imply a quantum advantage.
\end{abstract}

\section{Introduction}
Quantum teleportation transfers an unknown quantum state from Alice to Bob using a shared entangled state, a local Bell measurement, and classical communication.\cite{bennett1993,nielsen2000} In practice, however, the resource may undergo decoherence while it is distributed or stored. Noise can reduce the resulting fidelity,\cite{wang2024autoencoder} and the usefulness of a mixed resource depends on the teleportation protocol and the entanglement available.\cite{horodecki1996,verstraete2003} We consider how to protect the shared resource during distribution.

Weak measurement offers a probabilistic approach to this problem. Unlike a projective measurement, it can change the relative amplitudes of a quantum state without completely removing coherence from the selected outcome. Partial measurements and their reversibility have been examined both theoretically and experimentally.\cite{paraoanu2011,katz2008} When a weak measurement is applied before a noisy channel, it can reduce the weight of a component that is particularly vulnerable to the noise. A subsequent reversal measurement may partly rebalance the amplitudes of the surviving state.\cite{wangqu2018weak} Korotkov and Keane analyzed decoherence suppression through measurement reversal,\cite{korotkov2010} and Pramanik and Majumdar applied weak measurement and reversal to teleportation under amplitude damping.\cite{pramanik2013} Both operations can fail. Assessing their benefit therefore requires the fidelity of the accepted trials and the probability of accepting a trial.

Recent work has extended measurement-based recovery beyond a simple premeasurement and reversal pair. Harraz, Zhang, and Cong studied amplitude-damping teleportation with environment-assisted measurements, and Harraz, Cong, and Nieto subsequently optimized the success probability of a tripartite protocol whose fidelity can reach unity.\cite{harraz2023eam,harraz2023tripartite} Zhang \emph{et al.} further considered feed-forward control and environment-assisted recovery under amplitude- and phase-damping noise.\cite{zhang2024tripartite} Such schemes can exploit additional measurement outcomes or environmental information, whereas the present study assumes that only the two local filtering outcomes are selected. If a prescribed fraction of the pairs must be retained, what is the highest conditional fidelity that the protocol can achieve? Comparing two filters with a single filter also requires optimizing each strategy under the same lower bound, since the strategies can attain their best fidelities at different success probabilities.

We study one-sided generalized amplitude damping (GAD), which allows both excitation and relaxation and includes ordinary amplitude damping (AD) as a limiting case.\cite{nielsen2000,gad2025xtype} Previous work has considered reversal optimization for teleportation under AD\cite{pramanik2013} and entanglement protection for X-type states under GAD.\cite{gad2025xtype} Here we maximize the conditional average teleportation fidelity for a fixed Bell--Pauli protocol over the two diagonal filters, subject to a minimum joint success probability $p_0$.

The key simplification is that fixing the product of the two filter amplitudes fixes both the surviving coherence and the contribution from channel-induced transitions. The remaining freedom changes a single diagonal weight. We show that one of its two feasible endpoints always attains the best fidelity at that product. We then prove that the global optimum can be found by comparing a finite set of algebraic candidates. Independent optimization of premeasurement alone and reversal alone lets us quantify the gain from adding either filter to the other.

Section 2 describes the protocol and noise model. Section 3 derives the success probability and conditional fidelity used in the optimization in Section 4. Section 5 gives the single-filter benchmarks. Section 6 presents the numerical checks and results, Section 7 discusses their scope, and Section 8 concludes.

\section{Weak Measurement and Quantum Teleportation}
\subsection{Weak measurement and its reversal}
Here a weak measurement yields partial information in the computational basis while allowing coherence to survive in the accepted outcome. We use a two-outcome generalized measurement and retain only one outcome. To illustrate its action on a single qubit, consider $|\psi\rangle=\alpha|0\rangle+\beta|1\rangle$, with $|\alpha|^2+|\beta|^2=1$. The diagonal operator for the accepted outcome changes the relative amplitudes of the two basis states. The squared norm of the resulting vector gives the acceptance probability. When this probability is positive, normalizing the vector gives the conditional state.

We consider the accepted weak-measurement operator $W$ and the accepted reversal operator $V$,
\begin{equation}
 W=\begin{pmatrix}1&0\\0&r\end{pmatrix},\qquad
 V=\begin{pmatrix}s&0\\0&1\end{pmatrix},
 \label{eq:filters}
\end{equation}
where \(r\) and \(s\) are the amplitude transmission factors of the premeasurement and reversal filters, respectively, with \(0\le r,s\le1\). Filtering changes the relative amplitudes probabilistically. We retain the resource only if both outcomes are accepted. The corresponding complementary measurement operators may be chosen as $\overline W=\operatorname{diag}(0,\sqrt{1-r^2})$ and $\overline V=\operatorname{diag}(\sqrt{1-s^2},0)$, so that $W^\dagger W+\overline W^\dagger\overline W=I$ and $V^\dagger V+\overline V^\dagger\overline V=I$. The limiting value $r=1$ means that the first accepted operation is the identity, while $r=0$ completely removes the $|1\rangle$ component. Similarly, $s=1$ removes the reversal filter and $s=0$ suppresses the $|0\rangle$ component in the accepted reversal outcome.

For example, the accepted premeasurement maps the example state $|\psi\rangle$ to
\begin{equation*}
\frac{\alpha|0\rangle+r\beta|1\rangle}{\sqrt{|\alpha|^2+r^2|\beta|^2}},
\end{equation*} 
with probability $|\alpha|^2+r^2|\beta|^2$. By reducing the amplitude of the \(|1\rangle\) component before transmission, the premeasurement filter can reduce the effect of the \(|1\rangle\to|0\rangle\) transition.
After transmission, the reversal measurement attenuates the other basis component. This can partially compensate for the imbalance introduced by premeasurement. The reversal cannot deterministically invert the first measurement or the noisy channel, nor can it recover information irreversibly lost to the environment.

The physical motivation for the first filter is clearest for zero-temperature amplitude damping, which preferentially relaxes $|1\rangle$ to $|0\rangle$. At finite temperature, generalized amplitude damping also allows excitation from $|0\rangle$ to $|1\rangle$. Consequently, reducing the weight of the excited state before transmission is not always the best choice, and reversal need not improve the conditional fidelity for every channel setting. We therefore treat both filter parameters as optimization variables, subject to a lower bound on their joint acceptance probability. 

\subsection{Teleportation protocol with weak measurement and reversal}
\begin{figure}[t]
 \centering
 \includegraphics[width=0.88\linewidth]{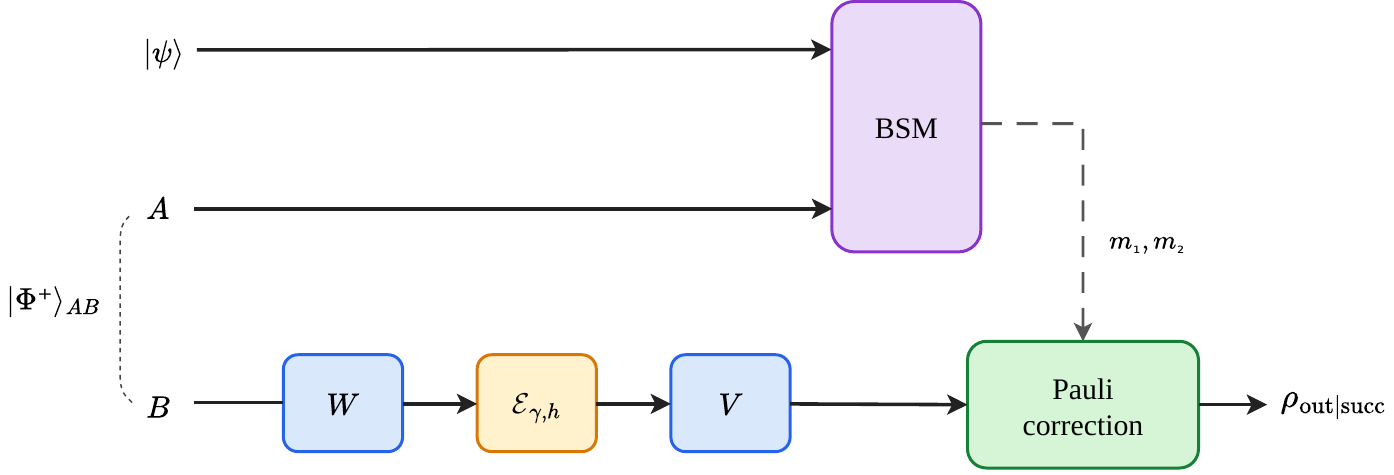}
 \caption{Teleportation using a filtered Bell resource. The operations $W$ and $V$ act on resource qubit $B$, with the GAD channel $\mathcal{E}_{\gamma,h}$ between them. Alice's Bell-state measurement (BSM) acts on the unknown input and resource qubit $A$. Its classical outcome controls Bob's Pauli correction on qubit $B$. The output state $\rho_{\mathrm{out}\mid\mathrm{succ}}$ is conditioned on successful resource filtering.}
 \label{fig:protocol}
\end{figure}

Resource distribution begins with the Bell pair
\begin{equation}
 |\Phi^+\rangle_{AB}=\frac{|00\rangle_{AB}+|11\rangle_{AB}}{\sqrt2}.
 \label{eq:bell-resource}
\end{equation}
As shown in Fig.~\ref{fig:protocol}, Alice keeps qubit $A$ and applies $W$ to qubit $B$. If the outcome is accepted, she sends the qubit through the generalized amplitude-damping (GAD) channel. Bob applies $V$ to $B$ upon arrival. The unknown teleportation input $|\psi\rangle$ is a separate qubit. It undergoes neither filtering nor GAD noise.

Once the filtered resource is distributed, Alice performs a Bell measurement on the unknown input and qubit $A$, and Bob applies the Pauli correction determined by her classical outcome. All four Bell outcomes are retained.

\subsection{Generalized amplitude-damping channel}
During distribution, only qubit $B$ interacts with the environment. We describe this interaction by the GAD channel with Kraus operators\cite{nielsen2000,gad2025xtype}
\begin{align}
 E_0&=\sqrt h\begin{pmatrix}1&0\\0&\sqrt{1-\gamma}\end{pmatrix},&
 E_1&=\sqrt h\begin{pmatrix}0&\sqrt\gamma\\0&0\end{pmatrix},\nonumber\\
 E_2&=\sqrt{1-h}\begin{pmatrix}\sqrt{1-\gamma}&0\\0&1\end{pmatrix},&
 E_3&=\sqrt{1-h}\begin{pmatrix}0&0\\\sqrt\gamma&0\end{pmatrix},
 \label{eq:kraus}
\end{align}
where $0<\gamma<1$ is the damping parameter and $0\leq h\leq1$ determines the relative weights of the two transition processes. The downward transition $|1\rangle\to|0\rangle$ occurs with probability $h\gamma$ for an initially excited qubit. The upward transition $|0\rangle\to|1\rangle$ occurs with probability $(1-h)\gamma$ for a qubit initially in the ground state. The conventional amplitude-damping channel is recovered when $h=1$, whereas $0<h<1$ allows transitions in both directions. With the GAD channel acting on qubit $B$ between the two accepted measurements, the unnormalized resource state is
\begin{equation}
 \widetilde\rho=\sum_{k=0}^{3}(I\otimes VE_kW)|\Phi^+\rangle\langle\Phi^+|(I\otimes WE_k^\dagger V).
 \label{eq:unnormalized-resource}
\end{equation}
Since the environment is not measured, the four Kraus contributions are summed incoherently.

\section{Teleportation Fidelity and Success Probability}
To evaluate Eq.~(\ref{eq:unnormalized-resource}), define $c_0=1-h\gamma$ and $c_1=1-(1-h)\gamma$. The four unnormalized Kraus-branch states are
\begin{align}
 |\phi_0\rangle&=\sqrt{\frac h2}\bigl(s|00\rangle+r\sqrt{1-\gamma}|11\rangle\bigr),&
 |\phi_1\rangle&=\sqrt{\frac{h\gamma}{2}}\,rs|10\rangle,\nonumber\\
 |\phi_2\rangle&=\sqrt{\frac{1-h}{2}}\bigl(s\sqrt{1-\gamma}|00\rangle+r|11\rangle\bigr),&
 |\phi_3\rangle&=\sqrt{\frac{(1-h)\gamma}{2}}\,|01\rangle.
 \label{eq:branchvectors}
\end{align}
Their incoherent sum, $\widetilde\rho=\sum_{k=0}^3|\phi_k\rangle\langle\phi_k|$, gives
\begin{equation}
 \widetilde\rho=\frac12
 \begin{pmatrix}
 c_1s^2&0&0&rs\sqrt{1-\gamma}\\
 0&(1-h)\gamma&0&0\\
 0&0&h\gamma r^2s^2&0\\
 rs\sqrt{1-\gamma}&0&0&c_0r^2
 \end{pmatrix}.
 \label{eq:resource-matrix}
\end{equation}
The branches associated with \(E_0\) and \(E_2\) contribute to the coherence between \(|00\rangle\) and \(|11\rangle\). In contrast, the branches associated with \(E_1\) and \(E_3\) contribute only diagonal terms. Consequently, the unnormalized resource state has an $X$-shaped matrix form.

Define $S$ and $J$ as twice the sums of the diagonal elements associated with the basis states $|00
\rangle,|11\rangle$ and $|01\rangle,|10\rangle$, respectively:
\begin{align}
 S&=c_0r^2+c_1s^2,\nonumber\\
 J&=\gamma\bigl[hr^2s^2+(1-h)\bigr].
 \label{eq:notation}
\end{align}
Since Eq.~(\ref{eq:resource-matrix}) describes the unnormalized resource state obtained when both filters succeed, its trace gives their joint success probability:
\begin{equation}
 P(r,s)=\operatorname{Tr}\widetilde\rho=\frac{S+J}{2}.
 \label{eq:success}
\end{equation}
For $P(r,s)>0$, the resource state conditioned on successful filtering is $\rho=\widetilde\rho/P(r,s)$.

In the standard teleportation protocol, the normalized Bell-state weights of the shared resource determine the probabilities of the Pauli operations in the resulting teleportation channel.\cite{bowen2001} We therefore evaluate the overlaps of the unnormalized resource state $\widetilde\rho$ with the four Bell states $|\Phi^\pm\rangle=(|00\rangle\pm|11\rangle)/\sqrt2$ and $|\Psi^\pm\rangle=(|01\rangle\pm|10\rangle)/\sqrt2$. The corresponding unnormalized Bell-state weights are
\begin{align}
 q_I&=\langle\Phi^+|\widetilde\rho|\Phi^+\rangle=\frac{S+2rs\sqrt{1-\gamma}}{4},&
 q_Z&=\langle\Phi^-|\widetilde\rho|\Phi^-\rangle=\frac{S-2rs\sqrt{1-\gamma}}{4},\nonumber\\
 q_X&=\langle\Psi^+|\widetilde\rho|\Psi^+\rangle=\frac J4,&
 q_Y&=\langle\Psi^-|\widetilde\rho|\Psi^-\rangle=\frac J4.
 \label{eq:bell}
\end{align}
These weights satisfy $q_I+q_Z+q_X+q_Y=P(r,s)$. Thus, for $P(r,s)>0$, the normalized Bell-state weights are $q_\mu/P(r,s)$, where $\mu\in\{I,Z,X,Y\}$. The difference between $q_I$ and $q_Z$ arises from the remaining coherence between $|00\rangle$ and $|11\rangle$, whereas $q_X=q_Y$ because there is no coherence between $|01\rangle$ and $|10\rangle$.

With optimal Pauli relabeling, the largest normalized Bell-state weight is
\[
 f=\max_{\mu\in\{I,Z,X,Y\}}\frac{q_\mu}{P(r,s)}.
\]
We average the conditional teleportation fidelity over pure input states uniformly distributed on the Bloch sphere and retain all Bell-measurement outcomes. In the specified Bell--Pauli protocol, this gives\cite{horodecki1999,bowen2001}
\[
 F(r,s)=\frac{1+2f}{3}.
\]
Since $q_I\ge q_Z$ for $r,s\ge0$, substituting Eq.~(\ref{eq:bell}) gives
\begin{equation}
 F(r,s)=\frac13\left(1+\frac{\max\{S+2rs\sqrt{1-\gamma},J\}}{S+J}\right).
 \label{eq:fidelity}
\end{equation}
The term $2rs\sqrt{1-\gamma}$ is the coherence contribution to the Bell-state weights. For $P(r,s)>0$, Eq.~(\ref{eq:fidelity}) gives $F(r,s)>2/3$ if and only if $2rs\sqrt{1-\gamma}>J$. In this regime, at fixed $rs$, reducing $S$ increases the conditional fidelity but decreases the joint success probability $P(r,s)=(S+J)/2$.

\section{Optimization of Filter Parameters}
\label{sec:4}
We maximize the conditional average teleportation fidelity over the filter parameters $r$ and $s$ subject to a lower bound on the probability of successful filtering. The optimization problem is
\begin{equation}
 \begin{aligned}
  \max_{0\le r,s\le1}\quad &F(r,s)\\
  \text{subject to}\quad &P(r,s)\ge p_0,
 \end{aligned}
 \label{eq:optimization}
\end{equation}
where $p_0\in(0,1]$ is the prescribed minimum success probability.

\subsection{Optimization at a fixed filter product}
The fidelity \(F(r,s)\) depends on the filter parameters through \(S\), \(J\), and the product \(rs\). 
We separate the filter product from the remaining degree of freedom by setting \(x=rs\) and \(z=r^2\). For a fixed \(x>0\), the quantity \(J\) becomes \(J(x)=\gamma[hx^2+(1-h)]\), and we have \(s=x/r\) and
\begin{equation}
 x^2\le z\le1,\qquad S=c_0z+\frac{c_1x^2}{z}.
 \label{eq:sz}
\end{equation}
Here $c_0,c_1>0$ because $0<\gamma<1$. As $z$ varies continuously over $[x^2,1]$, the attainable values of $S$ form an interval. Because $S$ is convex in $z$, its maximum occurs at an endpoint:
\begin{equation}
 S_{\max}(x)=\max\{c_0+c_1x^2,c_1+c_0x^2\}.
 \label{eq:smax}
\end{equation}
Differentiating $S$ with respect to $z$ gives the unconstrained minimizer $z=x\sqrt{c_1/c_0}$. Clipping it to $[x^2,1]$ yields
\begin{equation}
 z_*(x)=\min\{1,\max\{x^2,x\sqrt{c_1/c_0}\}\},\qquad
 S_{\min}(x)=c_0z_*(x)+\frac{c_1x^2}{z_*(x)}.
 \label{eq:sminexplicit}
\end{equation}
For $x>0$, this expression equals either $c_0+c_1x^2$, $c_1+c_0x^2$, or $2x\sqrt{c_0c_1}$, depending on the position of $x\sqrt{c_1/c_0}$ relative to $[x^2,1]$. Thus $S_{\min}$ is piecewise linear or quadratic in $x$.

Since $J(x)$ is fixed, the success-probability constraint $P(r,s)\ge p_0$ requires $S\ge 2p_0-J(x)$. Combining this with the attainable range of $S$ gives
\begin{equation}
 L(x)\le S\le U(x),\quad
 L(x)=\max\{S_{\min}(x),2p_0-J(x)\},\quad
 U(x)=S_{\max}(x).
 \label{eq:bounds}
\end{equation}
Here $L(x)$ and $U(x)$ are the lower and upper bounds of the feasible interval for $S$ at fixed $x$. A product $x>0$ is feasible precisely when $L(x)\le U(x)$.

\begin{proposition}
For any fixed feasible product $x=rs\in(0,1]$, the maximum conditional teleportation fidelity over $S\in[L(x),U(x)]$ is attained at $S=L(x)$ or $S=U(x)$.
\end{proposition}
\begin{proof}
Fix $x>0$. Then $J(x)$ and the coherence term $2x\sqrt{1-\gamma}$ do not change as $S$ varies. Since $q_I\ge q_Z$ and $q_X=q_Y$, only two distinct normalized Bell-state weights can determine the fidelity. Let $f_I$ and $f_X$ denote the normalized Bell-state weights associated with $q_I$ and $q_X$, respectively:
\begin{equation}
 f_I=\frac{S+2x\sqrt{1-\gamma}}{2(S+J(x))},\qquad
 f_X=\frac{J(x)}{2(S+J(x))}.
\end{equation}
Differentiating with respect to $S$ gives
\begin{equation}
 \frac{\partial f_I}{\partial S}=\frac{J(x)-2x\sqrt{1-\gamma}}{2(S+J(x))^2},\qquad
 \frac{\partial f_X}{\partial S}=-\frac{J(x)}{2(S+J(x))^2}.
\end{equation}
Since the success-probability constraint requires \(P(r,s)\ge p_0>0\), we have \(S+J(x)=2P(r,s)\ge2p_0>0\) throughout the feasible interval. Each derivative has a constant numerator and a strictly positive denominator, so its sign cannot change.
Therefore, both $f_I$ and $f_X$ attain their respective maxima at an endpoint of $[L(x),U(x)]$. Their pointwise maximum, and hence the conditional teleportation fidelity, is also maximized at one of these endpoints. Both endpoints are attainable because $S(z)$ is continuous on $[x^2,1]$ and its image contains the entire feasible interval.
\end{proof}

\subsection{Finite algebraic candidates and boundary cases}
\begin{proposition}
For $0<\gamma<1$, $0\le h\le1$, and $0<p_0\le1$, the global maximum of the constrained optimization problem in Eq.~(\ref{eq:optimization}) can be obtained by evaluating finitely many algebraic candidates, including the boundary case $rs=0$.
\end{proposition}
\begin{proof}
First consider $x=rs>0$. Proposition 1 reduces the search to the two curves $S=L(x)$ and $S=U(x)$. We show that each curve requires only finitely many candidate values of $x$. The function $S_{\min}(x)$ takes one of the forms $c_0+c_1x^2$, $c_1+c_0x^2$, and $2x\sqrt{c_0c_1}$, while $S_{\max}(x)$ is the larger of the first two expressions. Also, $J(x)=\gamma[hx^2+(1-h)]$. Thus, on each algebraic piece, these functions have degree at most two.

We partition $(0,1]$ at changes in the formula for $S_{\min}$ or $S_{\max}$. We also split the interval where the active lower bound switches ($S_{\min}=2p_0-J$), feasibility changes ($L=U$), or the maximizing Bell weight switches ($S+2x\sqrt{1-\gamma}=J$ on an endpoint curve). After the appropriate piecewise expressions are substituted, all these equalities have degree at most two in $x$. Their roots in $(0,1)$ are retained as breakpoints, together with $x=1$. An equality holding identically corresponds to coincident branches and creates no isolated breakpoint.

Within each feasible piece, both the endpoint formula and the relevant Bell weight have a fixed expression. Each normalized Bell-state weight along an endpoint curve is a rational function $N(x)/D(x)$, where $N$ and $D$ are polynomials of degree at most two and $D(x)=2[S(x)+J(x)]\ge4p_0>0$. An interior stationary point of a nonconstant branch satisfies
\begin{equation}
 N'(x)D(x)-N(x)D'(x)=0.
 \label{eq:stationary-candidates}
\end{equation}
Although each product may be cubic, their leading cubic terms cancel. The stationary-point equation therefore has degree at most two. If the stationary-point equation vanishes identically, the corresponding branch is constant on that interval, so evaluating either feasible endpoint is sufficient. Isolated feasible product values are already among the feasibility boundaries. Continuity at adjoining feasible pieces ensures that their endpoints are also covered. Consequently, only the retained breakpoints, stationary roots, and feasible interval endpoints need to be tested for $x>0$.

Since $s=x/r$ is undefined when $r=0$, we treat the case $x=0$ separately. At least one filter amplitude then vanishes. The attainable values of $S=c_0r^2+c_1s^2$ fill $[0,\max\{c_0,c_1\}]$, while $J=\gamma(1-h)$ is fixed. The success constraint leaves
\begin{equation}
 \max\{0,2p_0-J\}\le S\le\max\{c_0,c_1\}.
 \label{eq:xzero}
\end{equation}
If this interval is nonempty, the two relevant normalized Bell-state weights are $S/[2(S+J)]$ and $J/[2(S+J)]$. Since $J=\gamma(1-h)\ge0$ is fixed and $S+J\ge2p_0>0$, the former is nondecreasing in $S$ and the latter is nonincreasing. Their pointwise maximum therefore attains its maximum at an endpoint of the feasible interval. Any feasible sequence with $x\downarrow0$ has a subsequence of filter parameters converging to a feasible point with $rs=0$. Because $P\ge p_0>0$, the conditional fidelity is continuous at this limit, so no limiting optimum is missed.

Finally, the feasible parameter set is nonempty because $r=s=1$ gives $P(1,1)=1\ge p_0$. It is also compact, and the conditional fidelity is continuous on this set because $P(r,s)\ge p_0>0$. Hence a global maximum exists and is attained among the finitely many candidates identified above. \end{proof}

For numerical evaluation, we collect the feasible breakpoints and stationary roots from each algebraic piece, together with the admissible $x=0$ endpoints. We discard roots outside their defining pieces or violating $P\ge p_0$, and remove duplicate candidates within the numerical tolerance. For $x>0$, a selected endpoint value $S$ is converted back to filter parameters by solving $c_0z+c_1x^2/z=S$ for $z\in[x^2,1]$, followed by $r=\sqrt{z}$ and $s=x/r$. Each recovered pair is checked against the original constraints before evaluating its fidelity. This reconstruction need only return one feasible pair for each attainable $(x,S)$, because the fidelity depends on $r,s$ through $x,S$, and $J(x)$.

The finite-candidate reduction is exact for the specified diagonal filters and Bell--Pauli protocol. The numerical root finder does not provide certified root isolation.

\section{Comparison with Single-filter Protocols}
For each noise setting, we compare the two-filter optimum with the optima under $s=1$ (premeasurement only) and $r=1$ (reversal only). Each optimization uses the same lower bound $p_0$ on the joint filtering probability. We also report the unfiltered reference with $r=s=1$, for which $P=1$ and
\[
 F_0=\frac{4-\gamma+2\sqrt{1-\gamma}}{6}.
\]

For premeasurement alone, the trace-preserving channel leaves $P_{\mathrm{pre}}(r)=(1+r^2)/2$, and feasibility requires $r\ge\sqrt{\max\{0,2p_0-1\}}$. With $a=\sqrt{1-\gamma}$, the stationary points of the $I$ branch satisfy
\begin{equation}
 a(1-r^2)+\gamma(1-2h)r=0.
 \label{eq:single}
\end{equation}

For reversal alone, write $A_0=c_0+\gamma(1-h)$ and $A_2=c_1+\gamma h>0$. Then $P_{\mathrm{rev}}(s)=(A_0+A_2s^2)/2$, so feasibility requires $s\ge\sqrt{\max\{0,(2p_0-A_0)/A_2\}}$. The stationary points of the $I$ branch satisfy
\begin{equation}
 a(A_0-A_2s^2)+(c_1A_0-c_0A_2)s=0.
 \label{eq:reversal-only}
\end{equation}
In each single-filter problem, the normalized $X/Y$ Bell weight is a ratio of affine functions of the squared filter amplitude with a positive denominator. Its derivative with respect to the squared amplitude has a constant sign or vanishes identically. An endpoint therefore attains its maximum. We evaluate the full fidelity at both feasible endpoints and at the feasible stationary points of the $I$ branch. This yields global optima for the two single-filter problems.

Let $F_{\mathrm{two}}^*$, $F_{\mathrm{pre}}^*$, and $F_{\mathrm{rev}}^*$ denote the independently optimized conditional fidelities. We report
\begin{equation}
 \Delta F=F_{\mathrm{two}}^*-F_{\mathrm{pre}}^*,
 \qquad
 \Delta F_{\mathrm{joint}}=F_{\mathrm{two}}^*
 -\max\{F_{\mathrm{pre}}^*,F_{\mathrm{rev}}^*\}.
 \label{eq:gains}
\end{equation}
Both gains are nonnegative because the two-filter parameter space contains both single-filter protocols. The first measures the gain from allowing a reversal when premeasurement is already available. The second measures the gain over the better of the two single-filter protocols. The achieved success probabilities $P^*$ can differ and are reported alongside the optima.

\section{Numerical Results}
We first check the numerical implementation of the finite-candidate method. We then compare the conditional fidelities and success probabilities attained by the four protocols.

\subsection{Computational validation}
We compared the finite-candidate method with sequential least-squares programming (SLSQP) at 31 channel and success-probability settings.\cite{kraft1988} For each setting, we used five fixed starting points, $(1,1)$, $(0,1)$, $(1,0)$, $(0.5,0.5)$ and $(0.91,0.65)$, and 16 additional points drawn uniformly from $[0,1]^2$ with the same NumPy random seed (20261016). We used SciPy 1.17.0 with \texttt{ftol}=$10^{-12}$ and a limit of 300 iterations, and assessed final feasibility by $P\ge p_0-10^{-9}$. All 651 runs met the feasibility tolerance. Across all 31 settings, the largest positive difference between the best SLSQP fidelity and the finite-candidate result was less than $10^{-12}$. The finite method evaluated 2--24 feasible candidates per setting (median 16). 

A 70-digit reevaluation of the fidelities of 41 selected solutions changed them by at most $2.22\times10^{-16}$ after conversion to double precision. A 2001-point fixed-product scan across 141 settings found no fidelity above the finite-candidate result. The 90-digit linear and quadratic root evaluation (mpmath 1.3.0) also met the $10^{-6}$ reference-root tolerance on all 6000 synthetic tests. On 120 physical settings, replacing the double-precision polynomial solver by the 90-digit evaluation produced the same optimal fidelities to double precision. The numerical checks use floating-point candidate evaluation and feasibility tolerances. Proposition~2 establishes the finite reduction in exact arithmetic.

\subsection{Fidelity, success probability, and reversal gain}
\begin{figure}[tbp]
 \centering
 \includegraphics[width=0.95\linewidth]{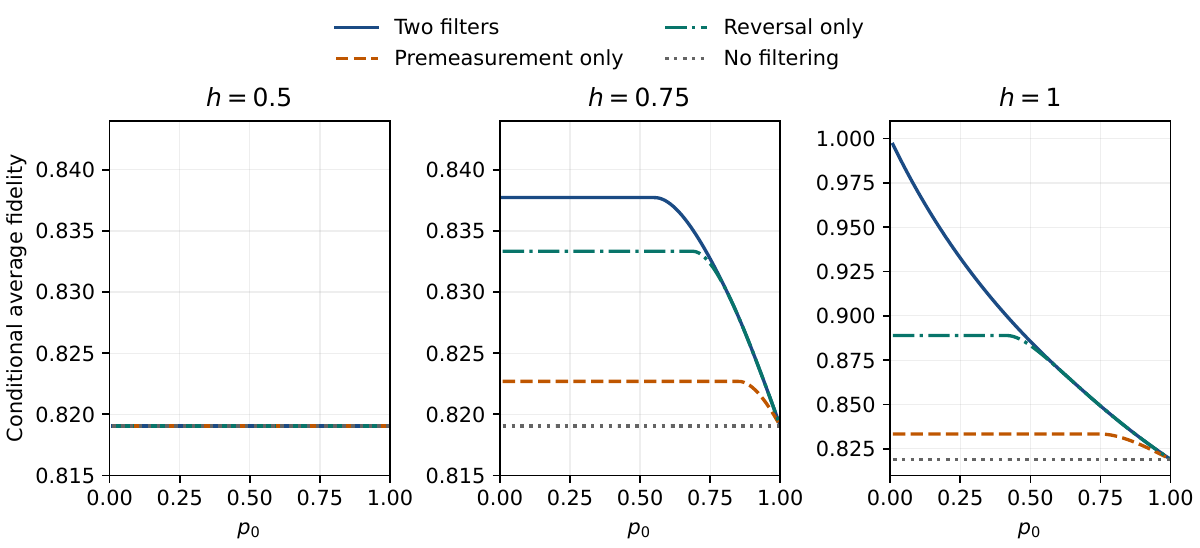}
 \caption{Conditional average teleportation fidelity versus the minimum success probability $p_0$ for $\gamma=0.5$. Filtered protocols are optimized independently. Curves connect numerical solutions at 100 values of $p_0$ from $0.01$ to $1$.}
 \label{fig:frontier}
\end{figure}

\begin{figure}[tbp]
 \centering
 \includegraphics[width=0.96\linewidth]{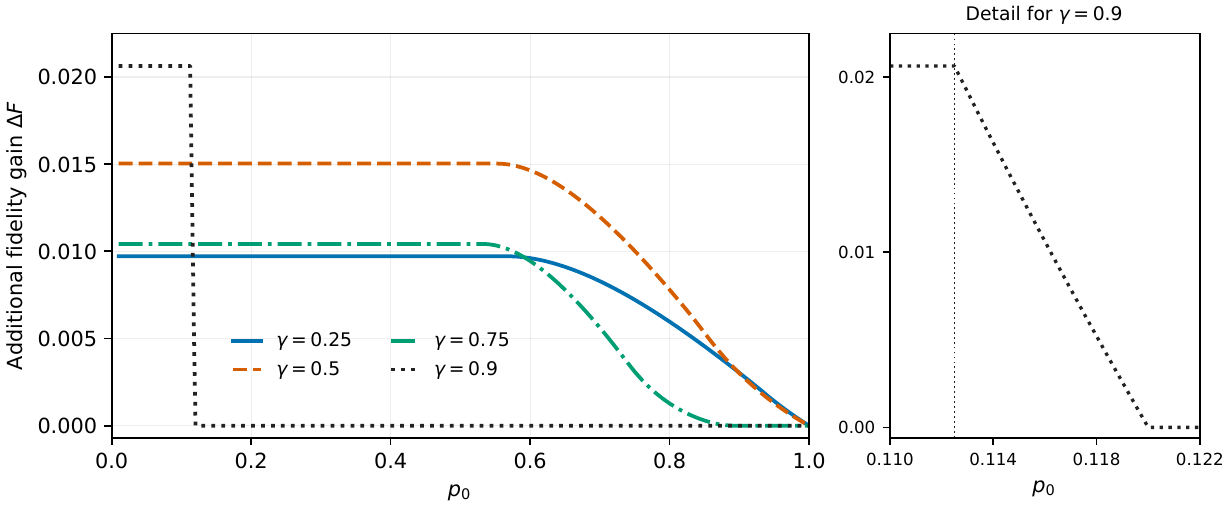}
 \caption{Additional conditional fidelity from allowing reversal, $\Delta F=F_{\mathrm{two}}^*-F_{\mathrm{pre}}^*$, versus $p_0$ for $h=0.75$. The right panel shows the change in the optimal Bell branch at $\gamma=0.9$. The dotted line marks the largest $p_0$ for which the two-filter solution reaches $2/3$ in that case.}
 \label{fig:gain}
\end{figure}

Figure~\ref{fig:frontier} compares the four protocols at $\gamma=0.5$. Figure~\ref{fig:gain} shows the gain over premeasurement alone for several $\gamma$ values at $h=0.75$. Table~\ref{tab:representative} lists the optimized fidelity $F^*$ and achieved probability $P^*$ and reports the two gains separately.

\begin{table}[htbp]
\setlength{\tabcolsep}{4.7pt}
\centering\small
\caption{Conditional fidelity, success probability, and fidelity gains at four
representative settings. Paired entries give $(F,P)$. The unfiltered protocol has
$P=1$. Filtered protocols are optimized independently under $P\ge p_0$.
Gains are calculated before rounding and expressed in percentage points.\label{tab:representative}}
{\begin{tabular}{@{}ccccccccc@{}}
\toprule
\multicolumn{3}{c}{\textbf{Setting}} &
\multicolumn{3}{c}{\textbf{A. Baseline protocols}} &
\multicolumn{3}{c}{\shortstack{\textbf{B. Joint optimization}\\
                              \textbf{and fidelity gains}}} \\
\midrule
$\gamma$ & $h$ & $p_0$ &
\shortstack{No\\filter} &
\shortstack{Premeasurement\\only} &
\shortstack{Reversal\\only} &
\shortstack{Two\\filters} &
$\Delta F$ &
$\Delta F_{\mathrm{joint}}$ \\
\midrule
0.5 & 0.75 & 0.5 & $0.819$ & $(0.823,\,0.852)$ & $(0.833,\,0.688)$ & $(0.838,\,0.552)$ & 1.50 & 0.44 \\
0.5 & 0.75 & 0.9 & $0.819$ & $(0.822,\,0.900)$ & $(0.825,\,0.900)$ & $(0.825,\,0.900)$ & 0.30 & 0.00 \\
0.5 & 1.00 & 0.5 & $0.819$ & $(0.833,\,0.750)$ & $(0.883,\,0.500)$ & $(0.886,\,0.500)$ & 5.23 & 0.23 \\
0.9 & 1.00 & 0.5 & $0.622$ & $(0.700,\,0.550)$ & $(0.670,\,0.500)$ & $(0.704,\,0.500)$ & 0.37 & 0.37 \\
\bottomrule
\end{tabular}}
\end{table}

For $\gamma=0.5$, $h=0.75$, and $p_0=0.5$, joint optimization improves fidelity by $0.44$ percentage points over reversal alone, the stronger single-filter protocol. The gain over premeasurement alone is $1.50$ percentage points. The two-filter optimum succeeds with probability $0.552$, compared with $0.688$ for reversal alone and $0.852$ for premeasurement alone. At $p_0=0.9$, the two-filter optimum is attained at $r=1$ and $s\approx0.916515$, so reversal alone achieves the same fidelity. For $h=1$ and $p_0=0.5$, the gain over premeasurement drops from $5.23$ to $0.37$ percentage points when $\gamma$ increases from $0.5$ to $0.9$.

At $\gamma=0.9$ and $h=0.75$, the $X/Y$ Bell branch yields $F_{\mathrm{two}}^*=2/3$ for $p_0\le0.1125$. The optimum uses the projective endpoints $r=s=0$. Equation~(\ref{eq:resource-matrix}) then gives the accepted product state $|01\rangle$, with $P=\gamma(1-h)/2=0.1125$. The premeasurement-only fidelity is approximately $0.646$ throughout this interval, producing the plateau $\Delta F$ of approximately $2.06$ percentage points. To determine whether the classical threshold can be exceeded, set $x=rs$ in the criterion following Eq.~(\ref{eq:fidelity}). The quadratic $2\sqrt{0.1}\,x-0.675x^2-0.225$ has a negative maximum on $[0,1]$, so $F>2/3$ is unattainable throughout this channel setting. Increasing $p_0$ above $0.1125$ excludes the product-state solution. As the right panel of Fig.~\ref{fig:gain} illustrates, the $X/Y$ optimum decreases before the $I$ branch becomes optimal near $p_0=0.120$.

\section{Discussion}
The two fidelity gains describe different operational comparisons. A positive $\Delta F$ supports adding reversal to a protocol that already permits premeasurement. A positive $\Delta F_{\mathrm{joint}}$ establishes a fidelity gain over the stronger of the two single-filter baselines at the stated probability floor. At the projective endpoint in Fig.~\ref{fig:gain}, the joint optimum improves on premeasurement alone but only reaches the classical benchmark.

\subsection{Comparison with related work}
Weak measurement and its reversal were established as probabilistic methods for suppressing decoherence before their use in teleportation.\cite{korotkov2010,paraoanu2011,katz2008} Pramanik and Majumdar studied weak-measurement-assisted teleportation under amplitude damping (AD), including reversal optimization and success probability.\cite{pramanik2013} Qiu \emph{et al.} studied individual weak-measurement and reversal operations in one-sided AD, providing a precedent for the single-filter comparisons.\cite{qiu2014} The relation between Bell-state weights and conditional average teleportation fidelity follows established teleportation results.\cite{horodecki1996,horodecki1999,verstraete2003}

Table~\ref{tab:comparison} compares the protocols and their optimization objectives. Previous studies have considered outcome-dependent flips,\cite{harraz2022flips} correlated damping,\cite{li2019correlated,wang2023memory} and environment-assisted measurements.\cite{harraz2023eam,harraz2023tripartite,zhang2024tripartite} These approaches differ from the present protocol in the available control operations, the noise model, or access to environmental information. Other studies optimize entanglement instead of teleportation fidelity, as in the GAD study of X-type states,\cite{gad2025xtype} or allow generalized teleportation measurements and recovery.\cite{lee2021,im2021}

\begin{table}[htbp]
\setlength{\tabcolsep}{4pt}
\centering\small
\caption{Closest related protocols and the scope of their optimization. AD denotes amplitude damping, EAM environment-assisted measurement, and WM/WMR weak measurement and its reversal.\label{tab:comparison}}
{\begin{tabular}{@{}>{\raggedright\arraybackslash}p{0.22\textwidth}>{\raggedright\arraybackslash}p{0.13\textwidth}>{\raggedright\arraybackslash}p{0.25\textwidth}>{\raggedright\arraybackslash}p{0.28\textwidth}@{}}
\toprule
Study & Noise & Allowed operations & Main objective \\
\midrule
Pramanik and Majumdar\cite{pramanik2013} & AD & WM and WMR & Reversal optimization, fidelity, and success probability \\
Qiu \emph{et al.}\cite{qiu2014} & One-sided AD & Individual WM or WMR & Fidelity with a single filtering operation \\
Harraz \emph{et al.}\cite{harraz2022flips} & AD & Conditional WM, flips, WMR & Fidelity with outcome-dependent protection \\
Li and Wang \emph{et al.}\cite{li2019correlated,wang2023memory} & Memory AD & WM and WMR & Teleportation under correlated damping \\
Wang \emph{et al.}\cite{gad2025xtype} & GAD & WM and WMR on X states & Concurrence and success probability \\
Harraz and Zhang \emph{et al.}\cite{harraz2023eam,harraz2023tripartite,zhang2024tripartite} & AD and related noise & EAM, feed-forward, recovery & Fidelity and success with environmental access \\
Lee and Im \emph{et al.}\cite{lee2021,im2021} & General & Generalized teleportation operations & Broader measurement/recovery optimization \\
Present work & One-sided GAD & Two diagonal filters with Bell--Pauli correction & Conditional fidelity with $P\ge p_0$ \\
\bottomrule
\end{tabular}}
\end{table}

The one-sided AD limit gives a direct check against Pramanik and Majumdar.\cite{pramanik2013} At $h=1$ and fixed $r>0$, maximizing Eq.~(\ref{eq:fidelity}) without an active success constraint gives
\[
 s_{\mathrm{AD}}=\frac{r\sqrt{1-\gamma}}{1+\gamma r^2}.
\]
With $r^2=1-p_2$, $s^2=1-q_2$, and $\gamma=D_2$ in their notation, this recovers their Eq.~(21). Proposition~2 extends the optimization to GAD with both amplitudes variable under $P\ge p_0$.

The GAD entanglement study of Wang \emph{et al.}\cite{gad2025xtype} uses the same GAD Kraus operators, with $\gamma=d$ and $h=r_{\mathrm{ref}}$ (where $r_{\mathrm{ref}}$ is the environment parameter in that reference). The diagonal filters have the same form under the substitutions $r=\sqrt{1-p_{\mathrm W}}$ and $s=\sqrt{1-q_{\mathrm W}}$. In that study, Eqs.~(7)--(13) describe two-sided filtering of X-type states, followed by concurrence and success-probability analysis. The present setting instead filters only the transmitted half of a Bell pair and optimizes the conditional average teleportation fidelity within the fixed Bell--Pauli protocol.

\subsection{Scope and limitations}
The finite-candidate reduction applies to diagonal filters, one-sided GAD noise, and the specified Bell--Pauli teleportation protocol. It does not establish optimality over arbitrary local operations, generalized measurements, or environment-assisted recovery schemes.

The curves interpolate numerical estimates of the optimized fidelity and reversal gain. They provide no interval-certified bounds between sampled points. We also assume ideal filtering operations and noiseless classical communication. Since the reported fidelity improvements concern accepted trials, they should be interpreted together with the corresponding success probabilities.

\section{Conclusion}
We derived the conditional teleportation fidelity and joint success probability for diagonal premeasurement and reversal under one-sided GAD. Within the fixed Bell--Pauli protocol, a finite set of algebraic candidates suffices to find the global optimum at any prescribed minimum success probability. In some settings, reversal alone attains this optimum. In others, using both filters improves on the better single filter at a lower achieved success probability. The strong-damping example shows that a fidelity gain over premeasurement alone can leave the protocol at the classical benchmark.

\section*{Statements and Declarations}
\noindent\textbf{Funding.} This research received no specific grant.

\noindent\textbf{Competing interests.} The author declares no competing interests.

\noindent\textbf{Code availability.} The optimization and validation scripts are available from the corresponding author upon reasonable request.

\noindent\textbf{Use of generative AI.} 
OpenAI ChatGPT (GPT-6) assisted with reviewing and revising the manuscript, writing Python code for the single-filter comparisons, and cross-checking the numerical results by comparing solver outputs.


\begin{thebibliography}{30}
\bibitem{bennett1993} C. H. Bennett, G. Brassard, C. Cr\'epeau, R. Jozsa, A. Peres, and W. K. Wootters, \textit{Phys. Rev. Lett.} \textbf{70} (1993) 1895, \url{https://doi.org/10.1103/PhysRevLett.70.1895}.
\bibitem{nielsen2000} M. A. Nielsen and I. L. Chuang, \textit{Quantum Computation and Quantum Information} (Cambridge University Press, Cambridge, 2000).
\bibitem{wang2024autoencoder} M.-M. Wang, \textit{Quantum Inf. Process.} \textbf{23} (2024) 30, \url{https://doi.org/10.1007/s11128-023-04239-z}.
\bibitem{horodecki1996} R. Horodecki, M. Horodecki, and P. Horodecki, \textit{Phys. Lett. A} \textbf{222} (1996) 21--25, \url{https://doi.org/10.1016/0375-9601(96)00639-1}.
\bibitem{verstraete2003} F. Verstraete and H. Verschelde, \textit{Phys. Rev. Lett.} \textbf{90} (2003) 097901, \url{https://doi.org/10.1103/PhysRevLett.90.097901}.
\bibitem{paraoanu2011} G. S. Paraoanu, \textit{EPL} \textbf{93} (2011) 64002, \url{https://doi.org/10.1209/0295-5075/93/64002}.
\bibitem{katz2008} N. Katz \emph{et al.}, \textit{Phys. Rev. Lett.} \textbf{101} (2008) 200401, \url{https://doi.org/10.1103/PhysRevLett.101.200401}.
\bibitem{wangqu2018weak} M.-M. Wang and Z.-G. Qu, \textit{Quantum Inf. Comput.} \textbf{18} (2018) 975--987, \url{https://doi.org/10.26421/QIC18.11-12-6}.
\bibitem{korotkov2010} A. N. Korotkov and K. Keane, \textit{Phys. Rev. A} \textbf{81} (2010) 040103(R), \url{https://doi.org/10.1103/PhysRevA.81.040103}.
\bibitem{pramanik2013} T. Pramanik and A. S. Majumdar, \textit{Phys. Lett. A} \textbf{377} (2013) 3209--3215, \url{https://doi.org/10.1016/j.physleta.2013.10.012}.
\bibitem{harraz2023eam} S. Harraz, J.-Y. Zhang, and S. Cong, \textit{Results Phys.} \textbf{55} (2023) 107164, \url{https://doi.org/10.1016/j.rinp.2023.107164}.
\bibitem{harraz2023tripartite} S. Harraz, S. Cong, and J. J. Nieto, \textit{Quantum Inf. Process.} \textbf{22} (2023) 83, \url{https://doi.org/10.1007/s11128-023-03830-8}.
\bibitem{zhang2024tripartite} P. Zhang, X. Lu, S. Kuang, and D. Dong, \textit{Results Phys.} \textbf{60} (2024) 107632, \url{https://doi.org/10.1016/j.rinp.2024.107632}.
\bibitem{gad2025xtype} M.-J. Wang, H.-J. Liu, L.-Z. Cao, Y. Yang, X. Liu, B. Sun, and J.-Q. Zhao, \textit{Entropy} \textbf{27} (2025) 350, \url{https://doi.org/10.3390/e27040350}.
\bibitem{bowen2001} G. Bowen and S. Bose, \textit{Phys. Rev. Lett.} \textbf{87} (2001) 267901, \url{https://doi.org/10.1103/PhysRevLett.87.267901}.
\bibitem{horodecki1999} M. Horodecki, P. Horodecki, and R. Horodecki, \textit{Phys. Rev. A} \textbf{60} (1999) 1888, \url{https://doi.org/10.1103/PhysRevA.60.1888}.
\bibitem{kraft1988} D. Kraft, \textit{A Software Package for Sequential Quadratic Programming}, Technical Report DFVLR-FB 88-28, Deutsche Forschungs- und Versuchsanstalt f\"ur Luft- und Raumfahrt, K\"oln (1988).
\bibitem{qiu2014} L. Qiu, G. Tang, X. Yang, and A. Wang, \textit{Ann. Phys.} \textbf{350} (2014) 137--145, \url{https://doi.org/10.1016/j.aop.2014.07.012}.
\bibitem{harraz2022flips} S. Harraz, S. Cong, and J. J. Nieto, \textit{EPJ Quantum Technol.} \textbf{9} (2022) 15, \url{https://doi.org/10.1140/epjqt/s40507-022-00134-1}.
\bibitem{li2019correlated} Y.-L. Li, C.-J. Zu, and D.-M. Wei, \textit{Quantum Inf. Process.} \textbf{18} (2019) 2, \url{https://doi.org/10.1007/s11128-018-2114-4}.
\bibitem{wang2023memory} M.-J. Wang \emph{et al.}, \textit{Entropy} \textbf{25} (2023) 736, \url{https://doi.org/10.3390/e25050736}.
\bibitem{lee2021} S.-W. Lee \emph{et al.}, \textit{Phys. Rev. Research} \textbf{3} (2021) 033119, \url{https://doi.org/10.1103/PhysRevResearch.3.033119}.
\bibitem{im2021} D.-G. Im \emph{et al.}, \textit{npj Quantum Inf.} \textbf{7} (2021) 86, \url{https://doi.org/10.1038/s41534-021-00426-x}.
\end{thebibliography}
\end{document}